\documentclass[aps,prl,reprint,amsmath,amssymb,floatfix,superscriptaddress]{revtex4-2}
\usepackage[T1]{fontenc}
\usepackage{mathptmx}
\usepackage{graphicx}
\usepackage{bm}
\usepackage{derivative}
\DeclareUnicodeCharacter{2009}{\,}
\usepackage[colorlinks=true,linkcolor=blue,citecolor=blue,urlcolor=blue]{hyperref}

\begin{document}

\title{Chiral Resonant Phase Control of Bragg Bandgaps in a Reconfigurable Magnonic Crystal}

\author{Jiahui Bi}
\altaffiliation{These authors contributed equally to this work.}
\affiliation{School of Physics, Wuhan University, Wuhan 430072, China}

\author{Weizhi Yan}
\altaffiliation{These authors contributed equally to this work.}
\affiliation{School of Physics, Wuhan University, Wuhan 430072, China}

\author{Yifan Wang}
\affiliation{School of Physics, Wuhan University, Wuhan 430072, China}

\author{Zhihui Yang}
\affiliation{School of Physics, Wuhan University, Wuhan 430072, China}

\author{Rui Xiong}
\affiliation{School of Physics, Wuhan University, Wuhan 430072, China}

\author{Kevin G. Fripp}
\affiliation{University of Exeter, Stocker Road, Exeter EX4 4QL, United Kingdom}

\author{Andrey~V.~Shytov}
\affiliation{University of Exeter, Stocker Road, Exeter EX4 4QL, United Kingdom}

\author{Volodymyr V. Kruglyak}
\email{V.V.Kruglyak@exeter.ac.uk}
\affiliation{University of Exeter, Stocker Road, Exeter EX4 4QL, United Kingdom}

\author{Sebastiaan van Dijken}
\email{sebastiaan.van.dijken@aalto.fi}
\affiliation{Department of Applied Physics, Aalto University School of Science, FI-00076 Aalto, Finland}

\author{Huajun Qin}
\email{qinhuajun@whu.edu.cn}
\affiliation{School of Physics, Wuhan University, Wuhan 430072, China}
\affiliation{Wuhan Institute of Quantum Technology, Wuhan 430206, China}

\date{\today}

\begin{abstract}
		We realize a reconfigurable magnonic crystal in which local Fabry–P$\acute{\mathrm{e}}$rot resonances control both the strengths and spectral positions of collective Bragg bandgaps. A periodic array of ferromagnetic nanostripes on a continuous yttrium-iron-garnet (YIG) film acts as an array of resonant spin-wave scatterers. The rapid variation of the single-resonator scattering phase near a Fabry–P$\acute{\mathrm{e}}$rot resonance modifies the conventional Bragg condition, leading to anomalous bandgap trajectories and bandgap reordering. Chiral coupling of the resonator to counterpropagating spin waves leads to a direction-dependent phase winding and associated nonreciprocity of the band structure. Experiments, micromagnetic simulations, and transfer-matrix calculations quantitatively account for these effects through a generalized Bragg relation. By combining nanostripes with different switching fields, we achieve magnetically controlled reconfiguration of the effective lattice period and band structure. Our results establish chiral resonant phase engineering as a route to reconfigurable and nonreciprocal magnonic crystals.
\end{abstract}

\maketitle

Magnonics explores spin waves—collective excitations of magnetic order—as a platform for wave-based information processing, where phase coherence, interference, and low dissipation may enable functionalities beyond conventional electronics \cite{Chumak2022, Flebus2024}. Within this framework, magnonic crystals provide a powerful route to engineering the spin-wave dispersion via a periodic modulation of magnetic properties \cite{Puszkarski2001, Nikitov2001, Chumak2008, Wang2009, Topp2010, Krawczyk2014, Vogel2015, Kruglyak2017, Chumak2017, Qin2018, Rana2019, Kuznetsov2025, Hyun2026}. This periodicity imposes a Bloch character on the spin-wave eigenmodes, giving rise to band structures with allowed and forbidden frequency regions, in analogy to electronic and photonic crystals \cite{Puszkarski2001}, yet with physics enriched by the inherent nonlocality and anisotropy of dipolar interactions. Conventional Bragg bandgaps in magnonic crystals arise from spin-wave scattering by the periodic magnetic landscape: the periodic modulation coherently couples modes with wave vectors differing by a reciprocal-lattice vector, lifting their degeneracy and opening a spectral gap. The gap width generally increases with the strength of the relevant periodic modulation. Achieving strong modulation without compromising spin-wave propagation is challenging, however, since patterning can increase magnetic damping \cite{Rana2019} and degrade material quality \cite{Levchenko2025}.

%

Localized magnonic modes \cite{Demokritov2001, Chen2026} provide access to rich physics and functionalities that are complementary to those of magnonic crystals. Magnonic resonators \cite{Kruglyak2021, Qin2021} mediate coupling between local magnonic modes and propagating spin waves in a nearby magnetic medium. This coupling enables efficient control of propagating spin-wave transmission and scattering \cite{Han2019, Fripp2021, Lutsenko2025, Fripp2026a}, whose nonlinearities can be resonantly enhanced for potential applications in magnonic neuromorphic computing \cite{Fripp2023, Fripp2026a, Lutsenko2026, Fripp2026b}. Stand-alone magnonic cavities enable spin-wave modulation in synthetic dimensions \cite{Xu2025} and nonlinear frequency conversion \cite{Heins2026}, in addition to coherent coupling of magnons to photons, phonons, and other excitations \cite{LachanceQuirion2020, Rao2023, Wang2023, Song2025}, with implications for quantum magnonics \cite{Li2020a, Harder2021, ZareRameshti2022, Yuan2022}. 

Can we reconcile collective, spatially distributed Bragg interference with local resonances and thereby combine the functionalities of magnonic crystals and resonators? The answer is not obvious. Indeed, magnonic crystals formed by direct near-field coupling between modes confined in different magnetic elements tend to trade resonance strength for transport: weak coupling preserves distinct resonances but produces narrow minibands, whereas stronger coupling promotes propagation at the expense of the modes’ local character \cite{Krawczyk2014, Kruglyak2017} while also broadening the resonances \cite{Fripp2021}. The challenge is then to integrate periodically arranged magnonic resonators with a continuous medium such that local resonances control spin-wave transmission without jeopardizing the favorable long-range propagation characteristics of the underlying medium. 

In this Letter, we overcome this trade-off by integrating magnonic Fabry–P$\acute{\mathrm{e}}$rot (FP) resonators into a low-loss, reconfigurable hybrid magnonic crystal. The latter is formed by a periodic array of ferromagnetic nanostripes fabricated atop a continuous yttrium-iron-garnet (YIG) film. The local FP resonance provides a frequency-dependent scattering amplitude and phase, while the stripe periodicity sets the spatial scale of Bragg interference. Their interplay enables selective tuning of magnonic bandgaps while preserving miniband transmission comparable to that of bare YIG and leads to an anomalous evolution of the bandgaps near the FP resonance. We show that this evolution originates from a chiral resonance-induced modification of the Bragg condition, resulting in nonreciprocal bandgap reordering. We further exploit the distinct switching fields of Py stripes of different widths to reconfigure the effective magnetic periodicity and the magnonic band structure. Micromagnetic simulations and transfer-matrix calculations corroborate our experimental observations.

In our experiments, 100-nm-thick YIG films were grown on (111)-oriented Gd$_3$Ga$_5$O$_{12}$ substrates by liquid-phase epitaxy \cite{Dubs2017}. The films exhibit a saturation magnetization of $M_s = 155$ kA/m and a Gilbert damping constant $\alpha = 2 \times 10^{-4}$, determined by broadband spin-wave spectroscopy \cite{Qin2018a}. Py stripes of 30 nm thickness, separated from YIG by a 10-nm-thick Ti spacer to suppress interlayer exchange coupling, were defined by electron-beam lithography and magnetron sputtering followed by lift-off. The stripe width $w$ and the lattice constant $a$ range from 0.2-0.5 $\mu$m and from 1-10 $\mu$m, respectively. After Py deposition, two 1-$\mu$m-wide Au/Cr microwave antennas, separated by 100 $\mu$m, were fabricated on the uncovered YIG film. Spin-wave transmission was measured using a vector network analyzer (VNA) and a super-Nyquist sampling magneto-optical Kerr effect microscope (SNS-MOKE) \cite{Dreyer2021, Qin2021a}. Micromagnetic simulations were performed using MuMax3 \cite{Vansteenkiste2014} with experimentally determined parameters.

\begin{figure}[tbp]
	\centering
	\includegraphics[width=\columnwidth]{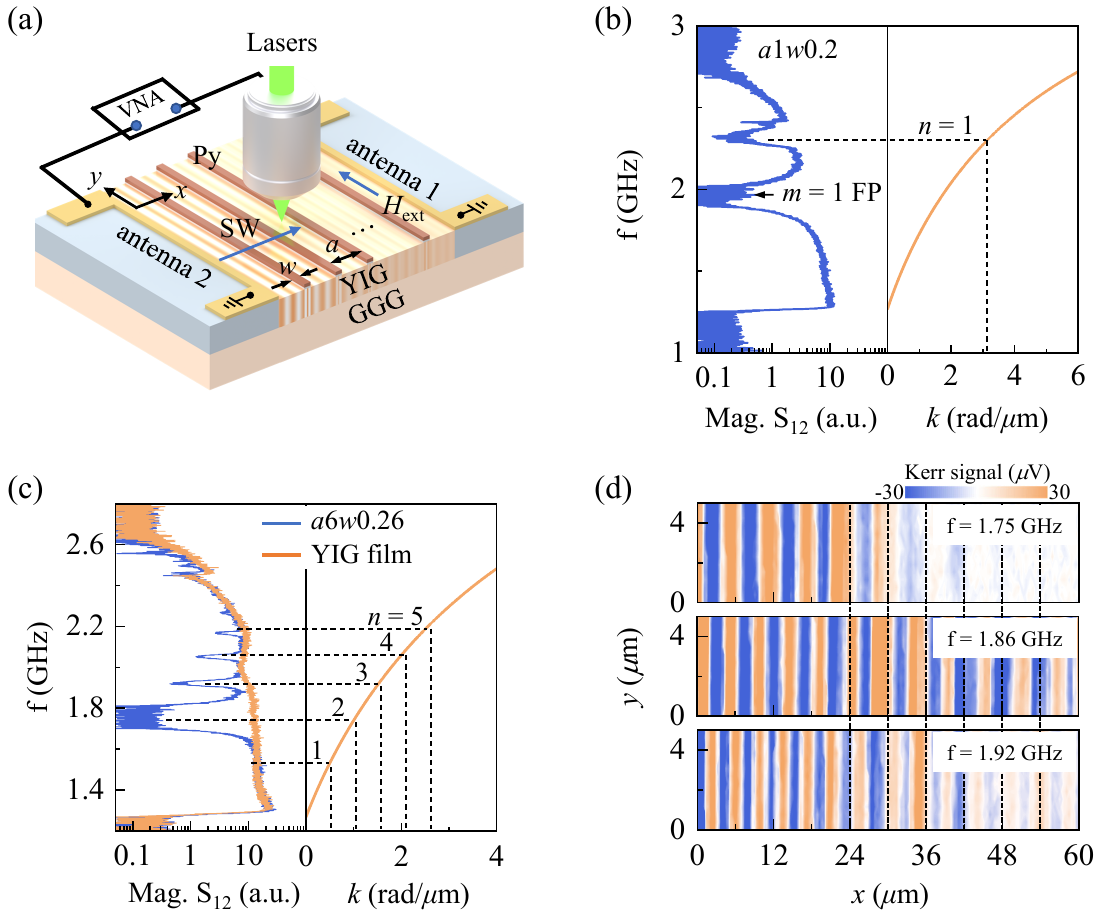}
	\caption{(a) Schematic of the experimental geometry. Periodic Py nanostripes patterned on a 100-nm-thick YIG film form a magnonic crystal, in which each YIG/Py bilayer region acts as a magnonic FP resonator. Spin waves are excited by a microwave antenna and detected using a VNA and SNS-MOKE in the Damon-Eshbach configuration. (b) Spin-wave transmission spectra (magnitude of S$_{12}$) measured for the $a1w0.2$ crystal (blue) at 10 mT. Right: calculated dispersion relation of a 100-nm-thick YIG film under the same bias field. Dashed lines mark the $n=1$ bandgap obtained from the Bragg condition $k=n\pi/a$ with $a=1~\mu$m. The arrow marks the $m=1$ FP gap. (c) Same as (b), but for the $a6w0.26$ crystal, with the reference spectrum of the bare YIG film (orange) shown for comparison. The dashed lines indicate the Bragg bandgaps for $n=1-5$. (d) SNS-MOKE maps of the $a6w0.26$ crystal at 1.75 GHz (FP gap), 1.86 GHz (miniband), and 1.92 GHz ($n=3$ bandgap) at 10 mT. The dashed lines indicate the FP resonator positions.}
	\label{Fig1}
\end{figure}

Figure \ref{Fig1}(a) schematically illustrates the measurement geometry. The hybrid magnonic structure consists of periodic Py stripes patterned on a 100-nm-thick YIG film. An in-plane magnetic field applied parallel to the Py stripes establishes the Damon–Eshbach configuration. Figure \ref{Fig1}(b) shows the spin-wave transmission spectrum, characterized by the magnitude of S$_{12}$, measured for a crystal labeled $a1w0.2$. In this notation, used hereafter, $a1$ and $w0.2$ denote the lattice constant $a=1~\mu$m and stripe width $w=0.2~\mu$m, respectively. The external magnetic field is 10 mT. A pronounced gap centered at 2 GHz with a width of approximately 200 MHz is attributed to the first-order FP resonance ($m=1$). Unlike a Bragg gap, this gap is a stop band of the individual FP resonator. It originates from destructive interference between the incoming spin waves and the mode circulating in the resonator, with the resonance condition given by $(|k_{2}|+|k_{3}|)w+\phi_0=(2m+1)\pi$. Here, $m$ is the resonance order, $k_{2}$ and $k_{3}$ are the two distinct spin-wave wavevectors corresponding to the same frequency but opposite propagation directions within the resonator, and $\phi_0$ denotes the total phase change caused by two internal reflections, effects of long-range dipolar fields, and a deviation of the effective resonator width from $w$ \cite{Qin2021}.

Another bandgap is observed around 2.32 GHz. Within this gap, the spin-wave transmission is suppressed by approximately one order of magnitude relative to that in the minibands, with a gap width of about 50 MHz. This bandgap originates from Bragg scattering in the periodic structure and satisfies the condition $k=n\pi/a$ with $n=1$. For the $a6w0.26$ crystal [Fig.\ref{Fig1}(c)], bandgaps up to fifth order are resolved in the S$_{12}$ spectrum measured at 10 mT. The center frequencies of the gaps agree with those predicted by the Bragg condition, marked by the dashed lines.

Notably, whereas the bandgaps exhibit strong suppression, the minibands support low-loss spin-wave propagation, with little to no additional loss (relative to a bare YIG film) observed for the minibands away from the FP gap [Fig. \ref{Fig1}(c) and Fig. S1 in the Supplemental Material (SM) \cite{SM}]. Spatially resolved maps of spin-wave propagation [Fig. \ref{Fig1}(d) and Fig. S2 in the SM \cite{SM}] confirm the strong suppression within bandgaps and efficient propagation within minibands. At 1.75 GHz, within the $m=1$ FP gap, spin-wave propagation terminates at the first FP resonator. In contrast, a 1.86 GHz mode within a miniband propagates through the crystal with a decay length of approximately 70 $\mu$m [Fig. S2 in the SM \cite{SM}]. At 1.92 GHz, corresponding to the $n=3$ bandgap, the spin-wave signal is strongly suppressed after the third FP resonator.

\begin{figure}[tbp]
	\centering
	\includegraphics[width=\columnwidth]{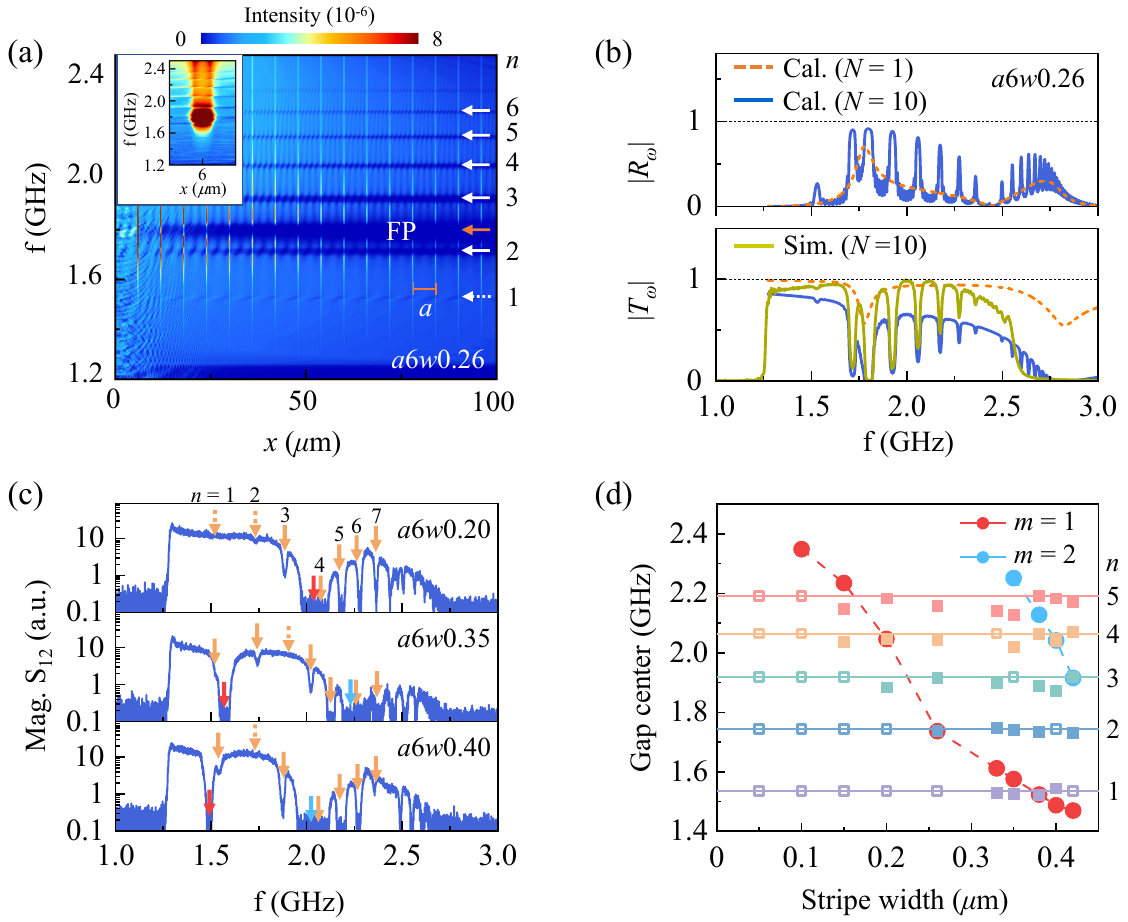}
	\caption{(a) Simulated spatial distribution of the spin-wave amplitude for the $a6w0.26$ crystal at 10 mT, showing the FP gap near 1.8 GHz and Bragg bandgaps of orders $n=1-6$. Inset: enlarged view of the spin-wave amplitude near the first FP resonator. (b) Calculated spin-wave reflection (top) and transmission (bottom) coefficients, $R_\mathrm{\omega}$ and $T_\mathrm{\omega}$, for a single FP resonator (orange) and an $a6w0.26$ crystal with $N=10$ resonators (blue). The simulated transmission spectrum of the crystal (yellow) is shown for comparison. (c) Measured spin-wave transmission spectra (magnitude of S$_{12}$) for the $a6w0.2$, $a6w0.35$, and $a6w0.40$ crystals at 10 mT. Orange arrows indicate Bragg bandgaps with orders $n=1-7$; dashed arrows denote absent bandgaps. Red and blue arrows indicate the first ($m=1$) and second ($m=2$) FP gaps, respectively. (d) Extracted center frequencies of the Bragg and FP gaps for $a=6~\mu$m crystals as a function of stripe width $w$. Horizontal lines indicate Bragg bandgap frequencies predicted by the conventional Bragg condition; solid and open squares denote observed and absent Bragg gaps, respectively.}
	\label{Fig2}
\end{figure}

To corroborate these experimental observations, we performed MuMax3 simulations with input parameters extracted from the measurements [Supplementary Note 1 in the SM\cite{SM}]. Figure \ref{Fig2}(a) presents the simulated spatial distribution of spin-wave modes over the frequency range $1.2-2.5$ GHz, excited by a sinc pulse applied over a 20-nm-wide region centered at $x=0$. The FP gap and the Bragg bandgaps for $n=2-6$ are clearly resolved, with gap-center frequencies in good agreement with those observed experimentally in Fig. \ref{Fig1}(c). The spin-wave amplitude is strongly suppressed within the gaps, whereas it remains substantial in the minibands even after propagation through YIG/Py bilayer regions spanning 100 $\mu$m. 

To elucidate the mechanism underlying the formation of the magnonic band structure, we examine the effective field in the YIG/Py bilayer. The external magnetic field is applied along the Py stripes, which are effectively infinitely long. Hence, the static demagnetizing fields are negligible, the static effective field is nearly uniform, and the remaining weak static magnetic contrast cannot account for the pronounced Bragg bandgaps observed experimentally. In contrast, even an isolated FP resonator can produce strong spin-wave reflection when its resonance condition is satisfied [inset of Fig. \ref{Fig2}(a)]. We model this reflection using MuMax3 simulations and parametrize the results using the formalism from \cite{Fripp2021} (Supplementary Note 1 and Fig. S3 in the SM \cite{SM}). Figure \ref{Fig2}(b) shows the calculated reflection and transmission coefficients, $|R_\mathrm{\omega}|$ and $|T_\mathrm{\omega}|$, for a single resonator with $w=0.26~\mu$m at an external field of 10 mT (dashed orange curves). At resonance, strong spin-wave reflection produces a pronounced transmission minimum corresponding to the $m=1$ FP gap. The reflection spectrum is strongly asymmetric: it has a broad high-frequency tail but decays rapidly on the low-frequency side. About midway between adjacent FP resonances, the reflection vanishes. 

The depth of Bragg transmission minima directly tracks the strength of the FP-resonance-induced spin-wave reflection. To account for Bragg resonances, we develop a hybrid approach in which transmission and reflection characteristics of a single FP resonator are fed into transfer-matrix calculations for an array of FP resonators [Supplementary Note 2 and Fig. S4 in the SM \cite{SM}]. Under the Bragg condition, the reflections from individual resonators interfere coherently, leading to a pronounced enhancement of the total reflection (blue peaks) and the opening of magnonic bandgaps (blue dips), as shown in the bottom of Fig. \ref{Fig2}(b). The calculated transmission spectrum agrees with the MuMax3 simulation (yellow curve), establishing that the bandgaps arise from coherent Bragg interference of spin waves resonantly scattered by individual FP resonators (Py stripes).

The asymmetry of the FP reflection provides a means to selectively control the depth of the bandgaps. Because the reflection is weak on the low-frequency side of an FP resonance, Bragg bandgaps formed in this frequency range are expected to be shallow or even absent. Consistent with this picture, the $n=1$ bandgap in Fig. \ref{Fig2}(b) is substantially shallower than the higher-order gaps. To investigate this effect systematically, we fabricated a set of magnonic crystals with a fixed lattice constant, $a=6~\mu$m, while varying the stripe width $w$. For fixed $a$, the Bragg condition fixes the bandgap frequencies, whereas the FP resonances shift with $w$. As $w$ increases from 0.2 to 0.4 $\mu$m, the $m=1$ FP gap shifts from 2.1 to 1.5 GHz [red arrows in Fig. \ref{Fig2}(c)]. Meanwhile, the $m=2$ FP gap appears on the high-frequency side for $w=0.35$ and $0.4~\mu$m (blue arrows). The resulting interplay between the fixed Bragg frequencies and tunable FP resonances leads to the selective suppression of Bragg bandgaps. Specifically, the $n=1$ and $2$ bandgaps disappear for $a6w0.2$, the $n=3$ bandgap for $a6w0.35$, and the $n=2$ bandgap for $a6w0.4$. For sufficiently narrow stripes, such as $w=0.08~\mu$m, the weak FP reflection results in the absence of Bragg bandgaps up to the seventh order [Fig. S5 in the SM \cite{SM}]. Figure \ref{Fig2}(d) summarizes the stripe-width dependence of the center frequencies of the FP and Bragg gaps at 10 mT; the corresponding measured and simulated transmission spectra are presented in Fig. S6 \cite{SM}. Most Bragg bandgaps below the $m=1$ FP resonance vanish (empty squares), while several gaps between the $m=1$ and $m=2$ FP resonances also disappear when they lie sufficiently far from either resonance. This confirms the FP resonances as the primary source of spin-wave scattering from which Bragg bandgaps can form.

\begin{figure}[tbp]
	\centering
	\includegraphics[width=\columnwidth]{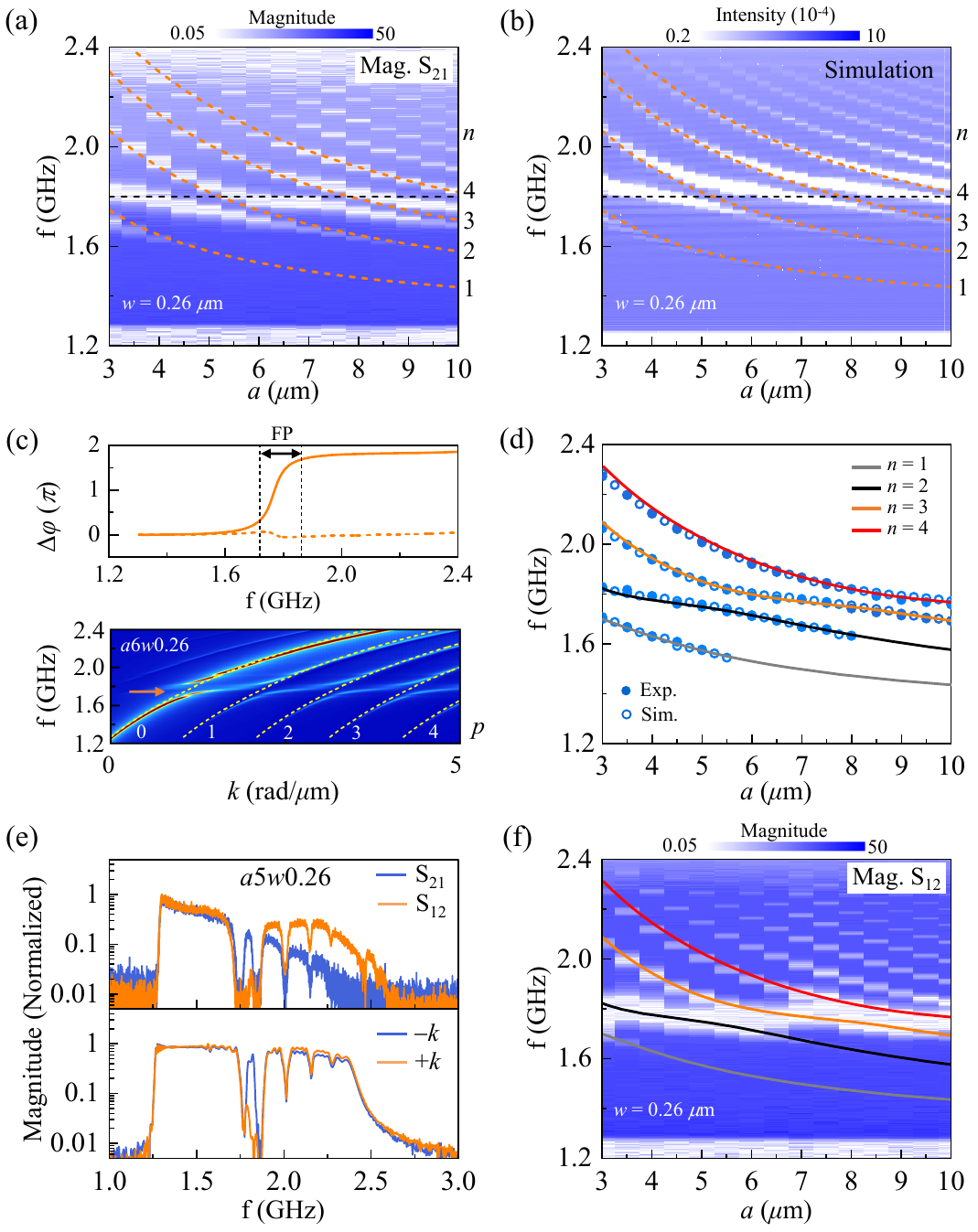}
	\caption{(a) Measured S$_{21}$ and (b) simulated spin-wave transmission spectra along the $-k$ direction as a function of lattice constant for $w=0.26~\mu$m at 10 mT. The horizontal dashed line indicates the $m=1$ FP gap center. The orange dashed curves indicate Bragg bandgap positions predicted by the conventional Bragg condition. (c) Spin-wave phase accumulation across a single FP resonator for $-k$ and $+k$ propagation. Bottom: Fourier transform of the spatial spin-wave amplitude map in Fig. \ref{Fig2}(a); dashed lines are fits to the Kalinikos-Slavin spin-wave dispersion relation. (d) Bragg bandgaps for orders $n=1-4$, extracted from experiment (solid circles) and simulation (empty circles) in (a) and (b), and calculated with the generalized Bragg relation. (e) Measured (top) and simulated (bottom) spin-wave transmission spectra for S$_{21}$ ($-k$) and S$_{12}$ ($+k$) propagation in the $a5w0.26$ crystal at 10 mT. (f) Measured S$_{12}$ as a function of lattice constant for $w=0.26~\mu$m at 10 mT.}
	\label{Fig3}
\end{figure}

We now investigate spin-wave transmission in a series of magnonic crystals in which we vary the lattice constant while keeping the stripe width fixed. Figures \ref{Fig3}(a) and \ref{Fig3}(b) show contour maps of the measured and simulated transmission spectra for $a=3$–$10~\mu$m with $w=0.26~\mu$m at an external magnetic field of 10 mT. The $m=1$ FP gap remains nearly pinned at $\sim1.8$ GHz because the FP resonance is primarily determined by the stripe width. In contrast, the Bragg bandgaps shift with $a$, following the Bragg condition applied to the spin-wave dispersion relation: $f(k_n)=\frac{\gamma}{2\pi}\sqrt{f_\mathrm{H}[f_\mathrm{H}+\mu_0M_\mathrm{s}(1+\mu_0M_\mathrm{s}/f_\mathrm{H}(1-\frac{1-e^{-k_nd}}{k_nd})\frac{1-e^{-k_nd}}{k_nd})]}$, with $f_\mathrm{H} = \mu_0 H_\mathrm{ext} + \frac{2A_\mathrm{ex}}{M_\mathrm{s}}k_n^2$ and $k_n = \frac{n\pi}{a}$, where $\mu_0H_\mathrm{ext}=10$ mT, $M_\mathrm{s}=155$ kA/m, $A_\mathrm{ex}=3.1$ pJ/m, and $d=100$ nm. Notably, when the Bragg bandgap approaches the FP resonance, the two features exhibit an anticrossing-like splitting together with enhanced suppression of the transmission. The resulting dispersion deviates markedly from the conventional Bragg prediction, revealing a strong interplay between the local FP resonance and collective Bragg scattering. Upon further increasing $a$, the Bragg bandgap moves below the FP resonance and rapidly loses contrast. This behavior is ascribed to the weak spin-wave reflectivity below the FP resonance, which suppresses the multiple-reflection processes required to sustain a pronounced Bragg bandgap, as demonstrated above.

To elucidate the origin of the anomalous bandgap evolution near the FP resonance, we examine the phase response of a single FP resonator more closely (Supplementary Note 1 in the SM\cite{SM}). As shown in Fig. \ref{Fig3}(c), the phase undergoes a rapid 2$\pi$ evolution across the resonance of a single FP resonator with $w=0.26~\mu$m. This phase winding is also evident in momentum space. A fast Fourier transform of the spatial spin-wave map in Fig. \ref{Fig2}(a) resolves several spin-wave bands, labeled $p=0-4$ in the lower panel of Fig. \ref{Fig3}(c). These bands follow the Kalinikos-Slavin dispersion relation \cite{Kalinikos1986}, with $k$ replaced by $k+2p\pi/a$. Across the FP gap (arrow), the lower branch of the $p$th band continuously evolves into the upper branch of the $(p+1)$th band, providing a momentum-space manifestation of the 2$\pi$ phase winding acquired by the spin wave across the FP resonance.

This phase accumulation modifies the conventional Bragg condition to $k(f)a+\varphi(f)/2=n\pi$, where $\varphi(f)$ is the frequency-dependent phase shown in Fig.~\ref{Fig3}(c). The resulting generalized Bragg relation accurately captures the experimentally and numerically observed bandgap positions over the full range of lattice constants [Fig. \ref{Fig3}(d)]. Thus, the frequency-dependent phase of a single FP resonator provides the missing ingredient for understanding the anomalous evolution of the Bragg bandgaps near the FP resonance.

The FP resonance is inherently nonreciprocal, due to the chiral dynamic dipolar interaction in the resonator \cite{Qin2021}. Accordingly, the phase accumulated across a single resonator depends on the propagation direction, exhibiting either a 2$\pi$ winding or almost no net phase change [Fig. \ref{Fig3}(c)]. This directional phase response renormalizes both the FP and Bragg bandgaps in a nonreciprocal manner. Figure \ref{Fig3}(e) compares the spin-wave transmission spectra S$_{21}$ ($-k$) and $S_{12}$ ($+k$) measured at 10 mT in the $a5w0.26$ crystal. An in-gap-like mode appears only for $-k$, consistent with micromagnetic simulations (bottom panel). Measurements on additional crystals with varying lattice constants and $w=0.26~\mu$m [Fig. \ref{Fig3}(f)] further demonstrate that the bandgaps obey the generalized Bragg relation, while the FP gap exhibits a pronounced propagation-direction dependence. When the two gaps approach each other, the FP gap is completely blocked for $-k$, giving rise to the observed in-gap-like transmission mode, but remains pronounced for $+k$, indicating a direction-selective renormalization of the band structure.

\begin{figure}[tbp]
	\centering
	\includegraphics[width=\columnwidth]{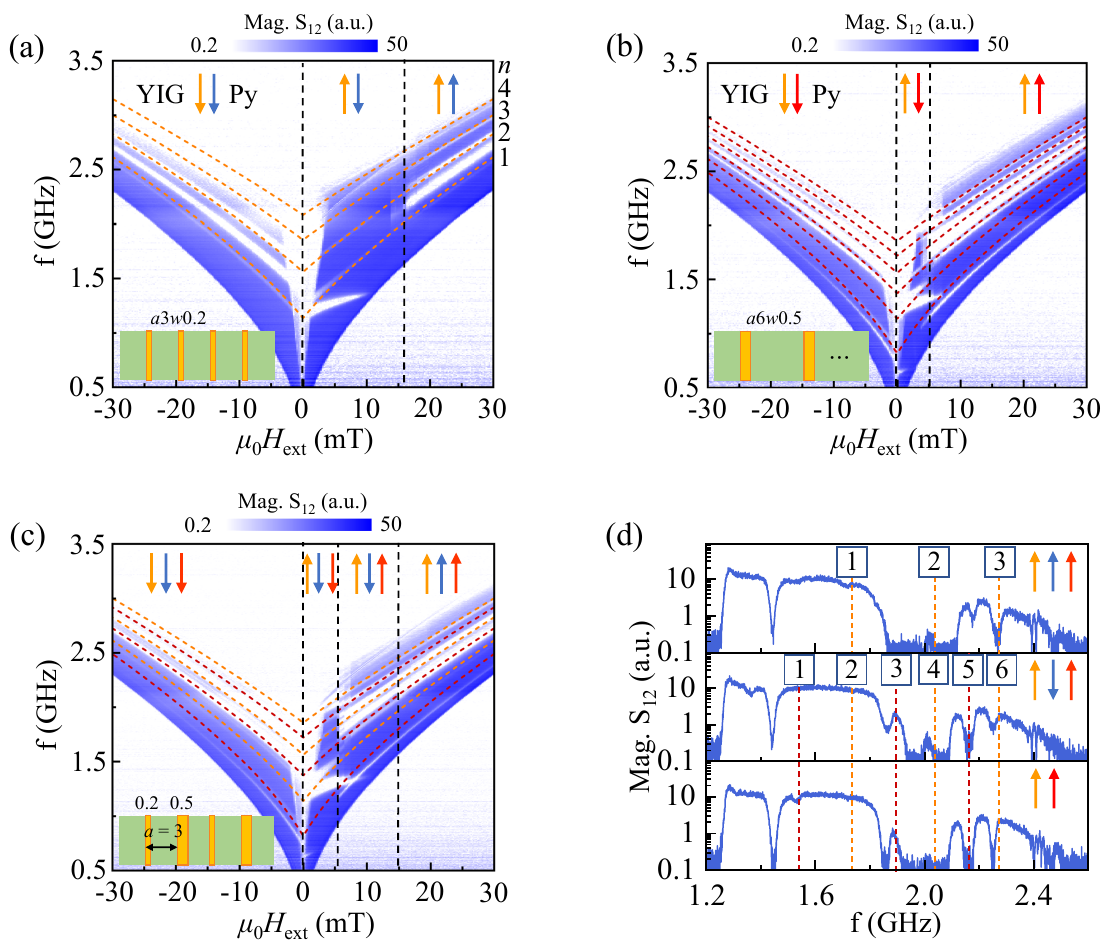}
	\caption{(a,b) Field-dependent spin-wave transmission spectra (amplitude of S$_{12}$) measured in the $a3w0.2$ (a) and $a6w0.5$ (b) crystals. (c) Field-dependent spectrum of the double-unit magnonic crystal comprising periodic Py stripes with alternating widths of $0.2$ and $0.5~\mu$m. The stripe pitch is 3 $\mu$m. In (a)-(c), the magnetic field is swept from $-$30 to 30 mT; arrows indicate the magnetization directions of the YIG film and the Py stripes, and the insets illustrate the Py stripe array on the YIG film. (d) Spin-wave spectra of the double-unit magnonic crystal in the parallel (top) and mixed (middle) magnetization states, together with that of the $a6w0.5$ crystal (bottom), measured at 10 mT.}
	\label{Fig4}
\end{figure}

Finally, we demonstrate the field-controlled reconfiguration of the FP-resonance-driven magnonic crystal. Due to the large width-dependent shape anisotropy of the Py stripes, their magnetizations can be switched independently of that of the YIG film \cite{Qin2021}. Reversing the relative magnetization from parallel (P) to antiparallel (AP) modifies the dynamic dipolar coupling between Py and YIG, thereby shifting the FP resonance and, in turn, the magnonic band structure. Figure \ref{Fig4}(a) shows the field-dependent spin-wave transmission (S$_{12}$ amplitude) measured in the $a3w0.2$ crystal. As the magnetic field is swept from $-$30 to 30 mT, the system evolves from P through AP and back to P. In the two P states, the FP ($m=1$) and Bragg ($n=1-4$) gaps occur at nearly identical frequencies, while the miniband intensities differ due to the nonreciprocal amplitude of magnetostatic surface spin waves. In the AP state, in contrast, the switching-induced downshift of the FP resonance suppresses all Bragg bandgaps over the $0-15$ mT range. A similar switching sequence occurs in the $a6w0.5$ crystal [Fig. \ref{Fig4}(b)], where the wider stripes switch at $\sim$5 mT, enabling a micromagnetic control of the magnonic band spectrum.

This magnetic control can be further extended to the lattice degree of freedom by dynamically varying the effective lattice constant. Figure \ref{Fig4}(c) presents field-dependent spin-wave spectra of a double-unit magnonic crystal consisting of periodic Py stripes with a 3-$\mu$m pitch and alternating widths of 0.2 and 0.5 $\mu$m. Their distinct shape anisotropies enable sequential switching of the two stripe species, transforming the effective lattice constant from $a=3~\mu$m in the P state to $a=6~\mu$m in the state where only one stripe species has switched. At $0-5$ mT, both stripe types are antiparallel to the YIG magnetization, and the bandgaps disappear, leaving only the FP gap. Between 5 and 15 mT, the wider ($w=0.5~\mu$m) stripes switch first, yielding a mixed state with a spectrum characteristic of the $a6w0.5$ configuration. Above 15 mT, all stripes align parallel to the YIG magnetization, and the spectrum evolves into the combined response of the $a3w0.2$ and $a6w0.5$ configurations. Thus, sequential magnetization switching enables a field-reconfigurable periodicity experienced by the propagating spin waves. The resulting change in periodicity is directly resolved by comparing the spectra of the P and mixed states at 10 mT [Fig. \ref{Fig4}(d)]. In the P state, the two stripe species scatter similarly, and the bandgaps at $n=1-3$ follow the $a=3~\mu$m periodicity. In the mixed state, additional gaps appear at the odd orders $n=$ 1, 3, and 5 of the doubled period ($a=6~\mu$m), alongside the even orders $n=$ 2, 4, and 6 that coincide with the $a=3~\mu$m gaps. The close correspondence with the spectrum of the $a6w0.5$ crystal confirms the effective doubling of the lattice constant.

In summary, we have demonstrated chiral resonant phase control of Bragg bandgaps in low-loss magnonic crystals consisting of Fabry--P$\acute{\mathrm{e}}$rot resonators. The continuously unwrapped transmission phase advances the Bragg index by one across the Fabry--P$\acute{\mathrm{e}}$rot resonance for one propagation direction, while exhibiting no net winding for the opposite direction. This directional phase response generalizes the Bragg condition, producing bandgap reordering and nonreciprocal in-gap spin-wave modes. The stripe width and lattice periodicity enable flexible engineering of the FP resonance and Bragg reflection, leading to selective suppression of Bragg bandgaps and reversible spectral reconfiguration. Our results establish FP-resonance-controlled magnonic crystals as a versatile platform for reconfigurable chiral band-structure engineering, with potential applications in programmable devices and neuromorphic computing based on spin waves \cite{Chumak2022}.

This work was supported by the National Natural Science Foundation of China (Grant No.12374119) and the National Key Research and Development Program of China (No.2023YFA1406600 and No.2022YFA1402400). The work was further supported by mobility grants from the National Natural Science Foundation of China (Grant No.12411530046) and from the Research Council of Finland (Grant No.359795), and the Chinese Academy of Sciences President's International Fellowship Initiative (PIFI Grant No.2025PG0006). We acknowledge the support of the Center for Nanoscience and Nanotechnology and the Supercomputing Center at Wuhan University in China.

\textit{Data availability---}There are no publicly available research data or software supporting this manuscript. Requests for further information or data should be sent to the authors.



\bibliography{Bi_PRL}

\end{document}